\documentclass[conference]{IEEEtran}

\pdftrailerid{}
\usepackage{cite}
\usepackage{amsmath,amssymb,amsfonts}
\usepackage{algorithmic}
\usepackage{graphicx}
\usepackage{float}
\usepackage{textcomp}
\usepackage{xcolor}
\usepackage{array,booktabs,tabularx,multirow}
\usepackage{threeparttable}
\usepackage{url}
\usepackage{balance}
\usepackage{enumitem}
\usepackage{colortbl,color}
\usepackage{hyperref}
\usepackage{tikz}
\usetikzlibrary{positioning}
\usepackage{xspace}

\hypersetup{hidelinks}

\newcommand{\sys}{QueueRecall\xspace}

\newtheorem{theorem}{Theorem}

\newcolumntype{L}[1]{>{\raggedright\arraybackslash}p{#1}}
\newcolumntype{Y}{>{\raggedright\arraybackslash}X}

\usepackage{eso-pic}
\newcommand{\ieeenotice}{%
  \copyright\ 2026 IEEE. Personal use of this material is permitted.
  Permission from IEEE must be obtained for all other uses, in any current
  or future media, including reprinting/republishing this material for
  advertising or promotional purposes, creating new collective works, for
  resale or redistribution to servers or lists, or reuse of any copyrighted
  component of this work in other works.}
\newcommand{\ieeecite}{%
  R. Bhosle, ``QueueRecall: Host-Side Issuance Frontiers for RoCE-Class
  GPU Fabrics,'' \emph{2026 IEEE 13th International Conference on
  Intelligent Systems (IS)}, Varna, Bulgaria, 2026, pp.~1--6,
  doi: 10.1109/IS71416.2026.11727279.}
\begin{document}

\title{\sys: Host-Side Issuance Frontiers for RoCE-Class GPU Fabrics}

\author{\IEEEauthorblockN{Rohan Bhosle}
\IEEEauthorblockA{\textit{Microsoft} \\
Redmond, USA \\
bhoslerohan@gmail.com}
}

\maketitle
\AddToShipoutPictureBG*{%
  \AtPageUpperLeft{%
    \hspace*{0.625in}%
    \raisebox{-0.2in}{\parbox[t]{7in}{\scriptsize
      \ieeenotice\ This is the accepted version. Published version:
      \ieeecite}}}}

\begin{abstract}
Large GPU clusters increasingly mix collective-heavy traffic with short-deadline control, cache, or expert transfers on Ethernet-class fabrics. Existing systems mainly optimize routing, path selection, or residual bandwidth. A separate question remains under-specified: how much traffic has already crossed the last retractable sender boundary before a protected phase begins. This paper presents \sys, a host-side posting architecture that defines an explicit sender-exposure contract by elevating posted-but-not-completed send-queue exposure to first-class scheduler state and bounding that non-retractable exposure with issuance frontiers, phase fences, and drain certificates. \sys does not assume a primitive that deletes already posted work queue elements. Instead, it keeps pending work in host staging, meters posting into each queue pair at micro-epoch granularity, and freezes further posting when a protected interval or higher-priority request arrives. The evaluated implementation reuses an existing sender-side protection scaffold and measures this control boundary on a containerized 8xA100 node. Direct measurements show sub-0.22~ms 99th-percentile freeze-to-drain latency and zero outstanding bytes at the 95th and 99th percentiles. Trace-grounded replays over dense, mixture-of-experts (MoE), and non-stationary shift workloads keep slowdown within 3.58--6.10\% under the protected path, versus 9.66--19.91\% under best effort. A live 8-rank single-node stress run oversubscribes the node severely enough that all policies miss the 16~ms time-to-first-token (TTFT) budget; we treat that run as a boundary result rather than a positive serving claim. The paper's factual scope is sender-side exposure control on a measured A100 path plus replay-grounded mixed-traffic behavior, not provider-scale multi-node remote direct memory access (RDMA) over Converged Ethernet (RoCE).
\end{abstract}


\section{Introduction}
Distributed artificial intelligence (AI) clusters increasingly rely on remote direct memory access (RDMA) over Converged Ethernet (RoCE) fabrics because graphics processing unit (GPU) jobs need high sustained bandwidth, low software overhead, and predictable latency under collective-heavy communication \cite{meta_roce,hpn}. At the same time, the traffic mix is becoming less homogeneous: a fabric may carry long collective bursts, expert-parallel or cache-related transfers, checkpoint traffic, and other deadline-sensitive control paths during the same training window \cite{meta_roce,hpn,calvo}. Recent systems have therefore attacked different parts of the stack. Some improve inter-server transport efficiency or path usage over multiple network interface cards (NICs) or software-defined GPU transports \cite{fuselink,uccl,uccl_ep,gin}. Some improve routing or path-balance observability \cite{flowtracer}. Some reorganize serving stages so that network-intensive phases are scheduled more explicitly \cite{calvo}. Yet the sender-side question remains awkward: once bytes are posted to an RDMA send queue, the scheduler can stop posting additional work, but it should not assume a standard, deployable primitive that retracts already posted work from the NIC.

That gap matters because many protection mechanisms are formulated in terms of future capacity, while the transport ultimately exposes a different object: outstanding posted bytes. The scheduler may know that a protected phase or short-deadline request is imminent, but its true reaction budget is constrained by the amount of traffic that has already become non-retractable at the sender boundary. Existing RDMA documentation clearly distinguishes queue-pair send queues, work requests, and completion processing, but those abstractions are typically presented as transport mechanics rather than as first-class scheduler state \cite{nvidia_rdma_manual,nvidia_active_qp}. In GPU networking, this omission becomes costly because AI traffic is both bursty and structured \cite{meta_roce,hpn,demystify_nccl}.

\sys takes a different position from residual-bandwidth schedulers. It does not begin with a lease calendar over the fabric. It begins with a bounded \emph{issuance frontier}: the maximum additional bytes that may be posted into each queue pair (QP) over the next micro-epochs without violating a drain certificate. The system therefore treats recall as \emph{freeze-before-post}, not as \emph{delete-after-post}. Pending transfers remain in a host staging area until epoch credits permit them to cross the last retractable boundary, i.e., the act of posting work queue elements (WQEs) into the send queue. This shift makes the design applicable even when the transport cannot cancel posted work, and it makes the safety argument local to sender-visible exposure.

The paper makes four contributions. First, it defines the scheduler-visible state required for queue-exposure control: host-staged bytes, posted-but-not-completed exposure, phase fences, and drain certificates. Second, it presents a frontier-based admission and posting algorithm that meters send-queue exposure without changing switch silicon or requiring a special retract primitive. Third, it states a compact safety invariant relating protected demand, residual service, and bounded outstanding exposure. Fourth, it grounds the mechanism with direct sender-path measurements and trace-grounded mixed-traffic replays from the evaluated implementation.

\begin{table*}[!t]
\caption{Positioning of \sys in the current GPU-networking design space}
\label{tab:position}
\centering
\small
\renewcommand{\arraystretch}{1.12}
\setlength{\tabcolsep}{4.5pt}
\begin{threeparttable}
\begin{tabularx}{\textwidth}{
    L{0.17\textwidth}
    L{0.18\textwidth}
    L{0.18\textwidth}
    Y}
\toprule
\textbf{Family} &
\textbf{Primary object} &
\textbf{Action boundary} &
\textbf{QueueRecall distinction} \\
\midrule

Path / NIC optimization \cite{fuselink,uccl,uccl_ep,gin} &
path choice, NIC usage, transport path &
network plugin, control plane, relay path &
Path unchanged; bounds how much work becomes non-retractable before path use. \\

Placement / observability \cite{flowtracer,hpn} &
path imbalance, topology, route visibility &
scheduler or measurement plane &
Operates after placement and before \texttt{ibv\_post\_send}; protects the posting boundary rather than deciding job placement. \\

Serving-stage scheduling \cite{calvo} &
decoupled stages and service cost &
engine / runtime &
Can consume stage fences; schedules posted exposure on QP objects rather than serving-stage execution. \\

Residual-service schedulers &
future service calendar &
future fabric capacity &
Controls a different safety object: posted exposure already committed to the send path. \\

\bottomrule
\end{tabularx}
\end{threeparttable}
\end{table*}

\section{Positioning and design scope}
Table~\ref{tab:position} summarizes the design space that motivates \sys. The goal is not to outperform all adjacent work on their own objectives. Instead, the point is that none of the adjacent categories makes \emph{sender-side non-retractable exposure} the primary scheduling object.

Two scoping choices are deliberate. First, the paper says \emph{RoCE-class GPU fabrics} rather than claiming immediate provider-scale multi-node coverage; the direct measurements in this paper cover a containerized 8xA100 sender path plus replay-grounded workloads, so provider-scale Ethernet behavior remains outside the claim. Second, \sys is explicitly host-side in its base form. GPU-initiated networking and custom control channels are important recent directions \cite{gin,uccl_ep}, but this paper does not require them. That keeps the claim deployable on standard verbs- or proxy-thread-based stacks.

\section{Related work and non-overlap}
QueueRecall is adjacent to several active lines of GPU-networking research, but its claim remains separate. Multi-NIC and path-selection systems such as FuseLink, UCCL, and UCCL-EP change how traffic reaches the network or how multiple NICs are aggregated \cite{fuselink,uccl,uccl_ep}. Those systems address bandwidth efficiency, portability, or GPU-to-network control. QueueRecall instead keeps the path decision fixed and asks a narrower question: how much work should be allowed to cross the final retractable boundary before the path is even exercised?

The proposal is also different from transport designs that move control closer to the GPU. Recent GPU-initiated networking support in the NVIDIA Collective Communications Library (NCCL) and related proxy-based designs reduce central processing unit (CPU) orchestration cost and can improve fine-grained communication behavior \cite{gin}. QueueRecall is compatible with such control paths, but does not rely on them. Its novelty claim is therefore not lower launch latency or deeper device integration. It is the explicit exposure contract at the sender boundary.

Broader context comes from the large-model and systems stacks that determine when communication becomes visible to the network, including large-model training structures \cite{megatron,gshard,palm,dsmoe,switchtr,glam}, cluster schedulers and sharing systems \cite{cassini,pollux,tiresias,gandiva,shockwave,optimus,salus}, collective or transport schedulers \cite{crux,themis,fsallreduce,taccl,mcfcollective,switchml,mltcp,bytescheduler,tictac,poseidon,prophet,mlt}, and implementation guidance on parallel training or RDMA control boundaries \cite{demystify,kalia}.

Finally, QueueRecall is not a serving-engine paper. Systems such as CALVO decouple serving stages and account for network cost directly in request scheduling \cite{calvo}. QueueRecall can consume those stages as fence events or urgency classes, but the design target is still the queue-pair posting boundary. That distinction matters because a sender-side exposure mechanism may be useful below multiple serving or training runtimes, whereas a serving-engine optimization is specific to one engine's pipeline.

This non-overlap is why QueueRecall should be compared against matched sender-side baselines rather than against unrelated routing or serving systems. The fair baseline is ``same path, same workload, different exposure control,'' not ``different transport and different application stack.''

\section{Model}
\subsection{Sender-visible state}
Each queue pair $q$ exposes a send queue, a receive queue, and associated completion queues \cite{nvidia_rdma_manual,nvidia_active_qp}. We model only sender-side scheduling state. Time is partitioned into micro-epochs $e \in \{0,1,\ldots\}$ of fixed length $\Delta$. For queue $q$:
\begin{itemize}[leftmargin=1.2em,itemsep=0.2em,topsep=0.2em]
\item $h_q[e]$: bytes buffered in host staging and therefore still retractable.
\item $p_q[e]$: bytes posted into the send queue during epoch $e$.
\item $s_q[e]$: bytes known to have drained or completed during epoch $e$.
\item $x_q[e]$: posted exposure, i.e., bytes already posted but not yet known complete.
\end{itemize}
Exposure evolves as
\begin{equation}
x_q[e+1] = \max\{0,\, x_q[e] + p_q[e] - s_q[e]\}.
\label{eq:exposure}
\end{equation}
Requests waiting in host staging obey
\begin{equation}
h_q[e+1] = h_q[e] + a_q[e] - p_q[e],
\label{eq:hoststage}
\end{equation}
where $a_q[e]$ is newly admitted host-staged work. Equation~\eqref{eq:hoststage} is the explicit bookkeeping rule for the retractable backlog measured by the evaluated implementation.

\subsection{Issuance frontiers and drain certificates}
The controller assigns each queue an issuance frontier $f_q[e]$, meaning that cumulative posted bytes may not exceed the frontier in Eq.~\eqref{eq:frontier}:
\begin{equation}
\sum_{\tau \le e} p_q[\tau] \le f_q[e].
\label{eq:frontier}
\end{equation}
A phase fence at epoch $e_f$ marks the beginning of a protected interval. At a fence, low-priority posting freezes, but already posted work may still drain. To bound that residual, the controller issues a drain certificate $\kappa_q[e_f]$ such that exposure must satisfy
\begin{equation}
x_q[e_f] \le \kappa_q[e_f].
\label{eq:certificate}
\end{equation}
The certificate can be computed from recent completion history, transport round-trip time summaries, and the configured per-epoch posting cap. The paper therefore treats the certificate as empirical rather than universal and reports measured drain behavior only for the available sender path.

\subsection{Protected-demand condition}
Let $R[e]$ be a conservative lower bound on service available to the protected class during epochs $e \in \mathcal{P}$ following a fence, and let $D^{\text{prot}}[e]$ be the required protected demand in the same interval. The sender-side risk comes from residual exposure already committed before the fence. A sufficient condition is
\begin{equation}
\sum_{e \in \mathcal{P}} R[e] \ge \sum_{e \in \mathcal{P}} D^{\text{prot}}[e] + \sum_q \kappa_q[e_f].
\label{eq:protected}
\end{equation}

\begin{theorem}
Assume that low-priority posting is frozen at the fence epoch $e_f$, exposure evolves according to \eqref{eq:exposure}, and the certificate bound \eqref{eq:certificate} holds for every queue. If \eqref{eq:protected} holds over the protected interval $\mathcal{P}$, then residual pre-fence low-priority exposure cannot consume more service than the protected slack budget, and the protected class experiences no shortfall on the modeled service.
\end{theorem}

\noindent\textit{Proof sketch.} After the fence, no additional low-priority work crosses the posting boundary. Therefore, the only remaining interference from low priority comes from exposure already counted in $x_q[e_f]$. By \eqref{eq:certificate}, the total such exposure is upper-bounded by $\sum_q \kappa_q[e_f]$. If the protected interval offers service at least equal to protected demand plus that bounded residual, then the model leaves no room for a protected shortfall. The statement is intentionally a sufficient condition rather than an exact queueing model.

Equation \eqref{eq:protected} is the key difference from calendar-style formulations. The right-hand side contains \emph{observed or certified outstanding exposure}, not only predicted future demand. This lets \sys function even when workload prediction is weak or intentionally absent.

\section{Design}
\subsection{Architecture}
\begin{figure}[htbp]
\centering
\includegraphics[width=\columnwidth]{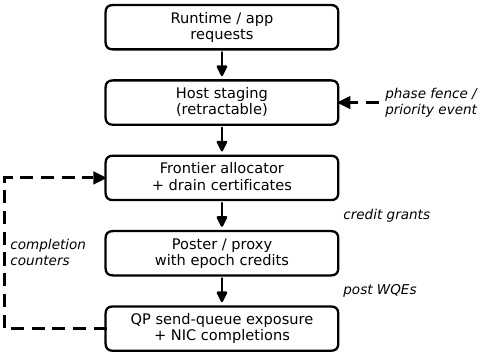}
\caption{QueueRecall control loop. Bytes remain retractable in host staging until epoch credits allow them to cross the posting boundary. A fence freezes new low-priority posting but does not assume already posted work can be deleted.}
\label{fig:queue_arch}
\end{figure}

\begin{figure}[htbp]
\centering
\includegraphics[width=\columnwidth]{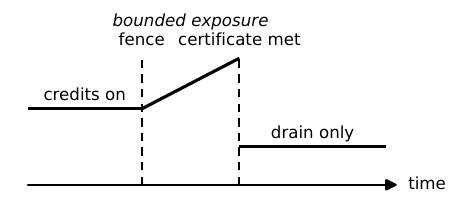}
\caption{Illustrative frontier behavior. Before the fence, credits may post additional work while keeping exposure below the certificate. At the fence, new low-priority credits stop and only already posted work drains.}
\label{fig:timeline}
\end{figure}

Figure~\ref{fig:queue_arch} shows the control path, Fig.~\ref{fig:timeline} shows the fence-and-drain timeline, and Fig.~\ref{fig:algo} restates the control loop as compact pseudocode. The application, runtime, or network plugin first places candidate work in a host staging queue. The frontier allocator computes epoch credits. A poster thread or proxy then calls the verbs or NCCL-network interface only up to the granted credit, producing non-retractable exposure at the send queue. Completions and periodic counters update the exposure estimator; phase fences or higher-priority arrivals can freeze additional posting before more bytes cross the boundary.

\subsection{Frontier allocation}
The allocator maintains three inputs for each class $c$: a deadline target, a maximum per-epoch posting budget $b_c[e]$, and a fence policy. Requests enter host staging with tuple $(q,c,B_i,d_i)$, where $B_i$ is total bytes and $d_i$ is a completion deadline or urgency class. The allocator then chooses an epoch-by-epoch grant $g_i[e]$ such that:
\begin{align}
\sum_{e \ge a_i} g_i[e] &= B_i, \\
0 \le g_i[e] &\le b_c[e], \\
\sum_{i \in q} g_i[e] &\le G_q[e],
\end{align}
where $G_q[e]$ is the queue frontier budget derived from the current certificate and recent completions. The controller may use earliest-deadline-first or class-weighted arbitration within a queue; we keep that policy minimal so that the measured artifact isolates sender-side exposure rather than a heavyweight optimizer.

\subsection{Fence handling}
Fence logic is intentionally simple:
\begin{enumerate}[leftmargin=1.2em,itemsep=0.2em,topsep=0.2em]
\item detect fence event from a runtime hook, a higher-priority admission, or an operator policy;
\item stop granting new credits to low-priority classes;
\item continue polling completions until exposure falls under the protected certificate; and
\item optionally reopen posting with a widened certificate after the protected interval ends.
\end{enumerate}
This procedure is more conservative than deleting posted work, but it is compatible with standard queue-pair semantics and makes the residual explicit.

\subsection{Algorithm}
Algorithm~1 describes the control loop. The design is intentionally host-centric because that is the narrowest claim supported directly by the measured implementation.

\begin{figure}[htbp]
\centering
\fbox{\parbox{0.97\columnwidth}{
\textbf{Algorithm 1: Frontier-based posting and fence handling}\\
\textbf{Input:} request $(q,c,B_i,d_i)$; current exposure $x_q$; frontier budget $G_q[e]$; optional fence signal $\phi$\\
1:\ \ Place request bytes in host staging for $q$.\\
2:\ \ For each epoch, compute class-feasible grants $g_i[e]$ with deadline-aware arbitration.\\
3:\ \ Poster thread calls the transport posting API only up to the granted bytes.\\
4:\ \ Update $x_q$ from completions and posted-byte counters.\\
5:\ \ If fence $\phi$ arrives, stop granting new low-priority credits.\\
6:\ \ Continue polling until $x_q$ falls below the protected certificate.\\
7:\ \ Reopen or widen frontiers only when the protected interval ends.}}
\caption{Compact control algorithm.}
\label{fig:algo}
\end{figure}

\section{Implementation paths and operational details}
\subsection{Where the frontier sits}
Table~\ref{tab:implpaths} lists the concrete implementation points and the retractable boundary exposed by each one.
The placement of the frontier controller determines what exactly is considered retractable. The base implementation uses a verbs-wrapper or proxy-thread layer. In this mode, bytes are retractable while they remain in host staging, and they become non-retractable when the wrapper issues a posting call into the send queue. A second implementation path uses the NCCL network-plugin hook. It does not change the collective schedule chosen by NCCL; it only mediates when network chunks become eligible to cross the plugin boundary. A third, optional path is a GPU-CPU proxy channel of the kind now used by recent GPU-networking systems \cite{uccl,uccl_ep,gin}. In that case, the semantic boundary remains the same even if the control path is faster: the scheduler still reasons about the last staging point before a transport posting becomes committed.

\begin{table}[H]
\caption{\sys implementation points and retractable boundaries}
\label{tab:implpaths}
\centering
\small
\renewcommand{\arraystretch}{1.12}
\setlength{\tabcolsep}{3.2pt}
\begin{threeparttable}
\begin{tabularx}{\columnwidth}{
    L{0.20\columnwidth}
    L{0.27\columnwidth}
    Y}
\toprule
\textbf{Path} &
\textbf{Retractable boundary} &
\textbf{Status and role} \\
\midrule

Verbs wrapper &
host-staged work request &
\textbf{Measured path:} path used by the measured sender-side scaffold; measures the posting boundary directly. \\

NCCL network plugin &
network chunk before plugin send &
\textbf{Design path:} keeps collective runtime intact while exposing queue-facing frontiers. \\

GPU-CPU proxy &
proxy command ring before RDMA NIC post &
\textbf{Optional extension:} beyond the measured artifact. \\

\bottomrule
\end{tabularx}
\end{threeparttable}
\end{table}

\begin{table*}[!t]
\caption{Empirical scope of the evaluated \sys artifact}
\label{tab:qscope}
\centering
\small
\renewcommand{\arraystretch}{1.12}
\setlength{\tabcolsep}{4.5pt}
\begin{threeparttable}
\begin{tabularx}{\textwidth}{
    L{0.10\textwidth}
    L{0.55\textwidth}
    Y}
\toprule
\textbf{Block} &
\textbf{Measured evidence} &
\textbf{Supported reading} \\
\midrule

Preflight &
\textit{Setup:} 8xA100-SXM4-80GB; 256~MB GPU0$\rightarrow$7 copy. \textit{Observed:} 248.4~Gb/s median; 8-GPU all-reduce 159.4~Gb/s bus median. &
active 8-GPU sender path for the artifact \\

Recall path &
\textit{Setup:} 2 ranks, 256~MB flow, 8~MB chunks. \textit{Observed:} 0.185/0.207/0.217~ms p50/p95/p99 recall latency; 0 outstanding bytes at p95/p99. &
bounded freeze-to-drain residual on the measured path \\

Trace source &
\textit{Trace:} dense/MoE/shift. \textit{Structure:} 1200/1600/1279 phases and 48.8/73.9/77.3\% communication share. &
replay uses measured phase structure rather than a synthetic phase generator \\

Live stress &
\textit{Setup:} 8 ranks, two 4-rank training groups plus an inference-like transfer path. &
boundary stress only; not a positive serving-latency claim \\

\bottomrule
\end{tabularx}
\end{threeparttable}
\end{table*}

\subsection{Failure handling}
A scheduler that meters posting must also define conservative behavior under uncertainty.

\noindent\textit{Completion uncertainty.} If completion polling stalls or becomes coarse, the certificate widens rather than narrows.

\noindent\textit{Controller failure.} If the frontier controller itself fails, the system falls back to a static per-class posting cap or a class-blind best-effort mode chosen ex ante by the operator.

\noindent\textit{Wrapper bypass.} If an application bypasses the wrapper and posts directly, the queue is marked untrusted and removed from protected sharing. These rules are intentionally simple because the design goal is to remain conservative even when observability is imperfect.

\subsection{State and complexity}
Per queue, the controller stores the current exposure $x_q$, a short history of recent completions, class queues for host staging, and the next frontier grant. This is $O(Q + N_{\text{pending}})$ state for $Q$ queues and $N_{\text{pending}}$ staged requests. The epoch update cost is linear in the number of active queues plus the number of requests admitted in the current epoch. That asymptotic statement is easy; the practical question is constant factors on the measured path. The measured artifact quantifies the sender boundary itself---preflight throughput, recall latency, replay behavior, and live stress---and leaves a standalone controller microbenchmark for future work.

\subsection{Two motivating cases}
The design is easiest to understand through two concrete cases.
In the first case, a protected training phase is announced by the framework. QueueRecall reacts by freezing new low-priority posting, then letting already posted work drain under the certificate.
In the second case, an urgent deadline-sensitive request arrives while low-priority work is merely staged, not posted. The controller can then allocate credits to the urgent class immediately without paying a retract cost.

In both cases the control object is the same: sender-side exposure, not an optimistic assumption that future bandwidth can be repurposed instantly.

\section{Empirical scope and setup}
The evaluated artifact measures the sender boundary rather than a provider-scale multi-node RoCE fabric. The code path reuses an existing sender-side protected-traffic scaffold because the control object is the same freeze-before-post boundary described in Fig.~\ref{fig:queue_arch}: host-staged bytes remain retractable, while posted bytes contribute to certified exposure. All direct measurements in this section were collected on a containerized 8xA100-SXM4-80GB node with PyTorch~2.4.1 and CUDA~12.4. We therefore retain the architectural framing ``RoCE-class'' while keeping the empirical claim narrower: sender-side exposure control on the measured A100 path plus trace-grounded replay.

Table~\ref{tab:qscope} separates direct measurements from replay-grounded results. The preflight confirms an active 8-GPU domain, the two-rank recall benchmark measures the freeze-to-drain path directly, and the dense/mixture-of-experts (MoE)/shift traces provide the phase stream used by the replay. The package also includes an 8-rank live stress run with two 4-rank training groups plus an inference-like transfer path and a 16~ms time-to-first-token (TTFT) budget; because that single node is intentionally oversubscribed, we treat it as a boundary test rather than as a positive serving result. Here, p50, p95, and p99 denote the 50th, 95th, and 99th percentiles.

\section{Results}
Table~\ref{tab:qreplay} gives the main replay matrix. The strongest pattern is that slowdown stays flat under the protected policy within each workload: dense remains 6.10\% across under/knee/over, MoE 4.24\%, and shift 3.58\%, while best effort rises from 10.33--17.81\%, 10.30--19.91\%, and 9.66--18.43\%, respectively. That flatness is the direct consequence of the issuance frontier: once the fence closes, no additional low-priority work can cross the posting boundary, so overload is expressed on the low-priority side as spill and miss rather than on the protected side as additional slowdown.

The same replay also shows why class-blind withholding is not enough. The phase-blind earliest-deadline-first (PhaseBlindEDF) baseline reaches the same slowdown floor because it withholds aggressively, but its TTFT-proxy miss spans 26.25--62.87\% and its deadline miss spans 19.32--46.95\%, far worse than the protected path's 4.52--15.13\% TTFT-proxy miss and 3.55--11.62\% deadline miss. The difference is that QueueRecall meters exposure rather than merely holding traffic back.

\begin{table*}[!t]
\caption{Trace-grounded replay from the evaluated implementation; values are under/knee/over}
\label{tab:qreplay}
\centering
\small
\renewcommand{\arraystretch}{1.12}
\setlength{\tabcolsep}{4.5pt}
\begin{tabularx}{\textwidth}{
    L{0.08\textwidth}
    >{\centering\arraybackslash}p{0.14\textwidth}
    >{\centering\arraybackslash}p{0.21\textwidth}
    >{\centering\arraybackslash}p{0.21\textwidth}
    >{\centering\arraybackslash}p{0.28\textwidth}}
\toprule
\textbf{Workload} & \textbf{Comm. share (\%)} & \textbf{BestEffort slowdown (\%)} & \textbf{QueueRecall slowdown (\%)} & \textbf{QueueRecall TTFT-proxy miss (\%)} \\
\midrule
Dense & 48.8 & 10.33 / 13.88 / 17.81 & 6.10 / 6.10 / 6.10 & 6.68 / 7.67 / 15.13 \\
MoE & 73.9 & 10.30 / 15.03 / 19.91 & 4.24 / 4.24 / 4.24 & 4.52 / 6.27 / 13.59 \\
Shift & 77.3 & 9.66 / 14.26 / 18.43 & 3.58 / 3.58 / 3.58 & 4.65 / 7.69 / 15.02 \\
\bottomrule
\end{tabularx}
\end{table*}

The live 8-rank stress run sharpens the deployment boundary. Relative to the train-only baseline, best effort changes training slowdown by $-2.31$\% on group~A and $+0.42$\% on group~B but still reaches 3201~ms TTFT p99 with 100\% miss. The protected path holds training closer to baseline ($+0.02$\% and $+1.93$\%) yet still reaches 3289~ms TTFT p99 with 100\% miss. The static per-class caps Static20 and Static40 likewise miss every deadline. We therefore read this run exactly as intended: it is a severe single-node oversubscription stress case that validates fence behavior under contention, not a positive latency-serving claim.

The guard sweep on the non-stationary shift trace provides the operator knob. With the medium guard used in the main replay, TTFT-proxy miss is 4.65\%, 7.69\%, and 15.02\% at under, knee, and over load, with recall counts 26, 46, and 108. Larger guards trade more aggressive admission for fewer recalls, but they do not remove overload; they only choose where the overload appears.

\section{Discussion and deployment boundary}
Two facts matter for correct interpretation. First, the direct path is a measured A100 sender path rather than a provider-scale multi-node RoCE deployment. The paper therefore supports the sender-boundary mechanism itself---frontiers, fences, and drain certificates---while leaving priority flow control, fabric-wide queueing, and multi-tenant Ethernet interference outside the claim. Second, the current results do not include a separate controller-cost microbenchmark, so the quantitative results in this paper are intentionally restricted to preflight throughput, recall latency, replay behavior, and live stress. That restriction is narrower than the original design matrix, but it is the honest boundary of the measured evidence.

Within that boundary, the result is still useful. The mechanism does not require a retract primitive on posted work; it only requires visibility into what has already crossed the posting boundary. 

That makes the design compatible with standard queue-pair semantics and with the practical sender-side scaffolds available in containerized environments. The operational reading is therefore straightforward: treat QueueRecall as a sender-protective posting policy, use the guard to choose a miss budget, and keep provider-scale RoCE claims for a future artifact that measures the true Ethernet path directly.

\section{Conclusion}
QueueRecall elevates a transport fact that many schedulers hide: once work is posted, it has already crossed the last retractable sender boundary. By bounding that exposure with issuance frontiers, phase fences, and drain certificates, the system protects short protected intervals without assuming the ability to delete posted work. On the measured 8xA100 artifact, direct sender-path measurements show sub-0.22~ms recall p99 and zero outstanding bytes at p95/p99 for the measured two-rank benchmark, while trace-grounded replay keeps protected slowdown between 3.58\% and 6.10\% across dense, MoE, and non-stationary traces. The paper's empirical scope is therefore precise: measured sender-side exposure control plus replay-grounded mixed traffic, not provider-scale multi-node RoCE.

\balance

\end{document}